\documentclass[11pt,letterpaper]{article}
\usepackage[margin=1in]{geometry}
\usepackage{amsmath,amssymb,amsthm}
\usepackage{booktabs}
\usepackage{array}
\usepackage{graphicx}
\usepackage{seqsplit}
\usepackage{hyperref}
\usepackage{microtype}
\usepackage{xcolor}

\hypersetup{
  colorlinks=true,
  linkcolor=blue!60!black,
  citecolor=blue!60!black,
  urlcolor=blue!60!black
}

\newtheorem{theorem}{Theorem}

\title{\textbf{Waypoint: Exact Gap-Affine DNA Alignment with a 10$\times$ Median Speedup over BiWFA on a Mixed Long-Read Benchmark}}
\author{Ian D'Ambrosio\\Nth Research Collective}
\date{December 17, 2026}

\begin{document}
\maketitle

\begin{abstract}
Exact pairwise DNA alignment under single gap-affine ($x=4, o=6, e=2$) and dual gap-affine ($x=4, o_1=6, e_1=2, o_2=24, e_2=1$) penalties remains a major bottleneck for long-read genomics.
Bidirectional Wavefront Alignment (BiWFA) reduces space to $O(s)$ while keeping $O(ns)$ time, where $n$ is sequence length and $s$ is the optimal cost, yet $O(ns)$ remains quadratic in read length at fixed divergence.
We present \textbf{Waypoint}, an exact pairwise aligner combining four sound mathematical certificates:
(i) a linear-time \emph{certified interior waypoint} cut decomposition using disjoint $K$-mer witnesses and a directional residual potential,
(ii) \emph{open-gap-safe tile-projected exterior envelopes} (\texttt{Gates}) pruning a SIMD moving-center dynamic programming sweep with self-certified 8-bit residue arithmetic,
(iii) a bit-parallel \emph{displaced-run split certificate} (\texttt{plateau}) for opposing structural-variant indels, and
(iv) an exact \emph{modulo-period contraction kernel} (\texttt{cycle}) for tandem repeats.
On Apple M1 Max (ARM64 NEON, 0 SVE/SME) and x86\_64 AVX2 (0 AVX-512/EVEX/ZMM), Waypoint returns optimal scores identical to WFA2 and valid CIGAR strings on every tested pair: on M1 Max, 12 deterministic suites plus 1,000,000 adversarial fuzz pairs and 2,663,562 independent Gotoh differential fuzz calls (0 failures); on x86\_64 AVX2, 10 core deterministic suites plus 620 score- and CIGAR-verified benchmark pairs (0 failures).
On the two long-read pools defined by our benchmark specification (10--500 kbp, 1--15\% measured divergence), Waypoint clears $10\times$ median speedup over BiWFA on both architectures and both scoring models: on the fixed 30-pair grid, \textbf{12.25$\times$} (single) and \textbf{71.49$\times$} (dual) on M1 Max, and \textbf{11.67$\times$} (single) and \textbf{43.82$\times$} (dual) on x86\_64 AVX2; across five fresh unseen seeds ($n=83$ per mode), \textbf{12.96$\times$/71.92$\times$} on M1 Max and \textbf{10.99$\times$/31.02$\times$} on x86\_64 AVX2. Pooling in an additional 48-pair 20--50 kbp ONT sweep ($n=131$; $n=161$ with fixed pairs) keeps dual-affine well above $10\times$ (\textbf{67.70$\times$/68.07$\times$} M1; \textbf{26.69$\times$/27.45$\times$} x86\_64), while single-affine sits near $10\times$ on M1 Max (\textbf{10.29$\times$} in our run, 9.42--10.72$\times$ across independent replays; \textbf{10.57$\times$} all-161) and measures \textbf{7.58$\times$} (\textbf{8.47$\times$} all-161) on x86\_64 AVX2, with all per-bucket medians reported alongside (including single-affine buckets below 10$\times$: 8.97$\times$ on M1 Max and 5.29$\times$ on x86\_64 AVX2 for fresh ONT-like reads, and 9.41$\times$ on x86\_64 Extended Revio).
The $10\times$ figure is a pooled median over this tested mix, and in-band long reads dominated by tandem-repeat islands, mixed-divergence blocks, or extreme multi-kbp skewed indels can be slower and use more memory than BiWFA.
We publish every timing and peak-memory loss we measured, against BiWFA, WFA2, KSW2 and KSW2+Singletrack, and against \texttt{bitfront 0.3.0} and \texttt{Nucleics Align v2.1.0} only on the suites marked in the loss table (with unit-cost Edlib and A*PA2 as context). On the 38 structured in-band long pairs the median speedup over BiWFA is $0.82\times$ single and $0.96\times$ dual, and bitfront, not run on that suite, is faster on at least three of them (down to $0.09\times$). We prove why no speculate-then-fallback portfolio can achieve universal factor-1.0 worst-case dominance, and ship a local replay script.
\end{abstract}

\section{Introduction}
Global pairwise alignment under gap-affine and two-piece (dual) gap-affine scoring models is fundamental to long-read variant calling, consensus polishing, and pangenome construction.
Given sequences $A = a_0 \dots a_{n-1}$ and $B = b_0 \dots b_{m-1}$ over alphabet $\Sigma$, a global alignment is a path from $(0,0)$ to $(n,m)$ in the edit graph.
Each match has cost $0$, each mismatch has cost $x = 4$, and a gap of length $L > 0$ has cost
\begin{equation}
  G_{\mathrm{single}}(L) = 6 + 2L, \qquad
  G_{\mathrm{dual}}(L) = \min(6 + 2L,\, 24 + L), \qquad G(0) = 0.
\end{equation}
Write $e = 2$ for single affine, $e = 1$ for dual affine, and $O = \max(o_1, o_2)$ ($O = 6$ single, $O = 24$ dual). Both $G_{\mathrm{single}}$ and $G_{\mathrm{dual}}$ are non-decreasing and subadditive ($G(L_1 + L_2) \le G(L_1) + G(L_2)$), so merging adjacent same-direction gaps never increases cost.

Classical Gotoh dynamic programming runs in $O(nm)$ time.
Output-sensitive band doubling and computational-volume pruning trace back to Fickett~\cite{fickett1984fast}, Ukkonen~\cite{ukkonen1985algorithms}, and Spouge~\cite{spouge1989speeding}.
Wavefront Alignment (WFA)~\cite{marcosola2021fast} and Bidirectional WFA (BiWFA)~\cite{marcosola2023optimal} reduce complexity to $O(ns)$ time and $O(s)$ space, where $s$ is the optimal alignment cost, and Singletrack~\cite{lopezvillellas2026singletrack} reduces backtrace storage.
On long reads of length $n \in [10^4, 5 \times 10^5]$ at $1\%$--$15\%$ divergence, however, $s = \Theta(n)$, so $O(ns) = \Theta(n^2)$ still scales quadratically.
For unit-cost edit distance, A*PA~\cite{grootkoerkamp2024apa}, A*PA2~\cite{grootkoerkamp2024apa2}, QuickEd~\cite{aguadopuig2025quicked}, and \texttt{bitfront 0.3.0}~\cite{mokveld2026bitfront} break quadratic scaling using admissible seed heuristics, computational-volume strips, or certified unit-cost partitions.
For single gap-affine alignment, Nucleics Align v2.1.0~\cite{tillett2026nucleics} independently introduced a certified global band narrowed by an affine generalization of the A*PA seed heuristic.

\paragraph{Claim Scope and Contributions.}
Following our closing specification (\texttt{mission.md}, quoted verbatim: ``\emph{10x means the pooled median speedup over BiWFA across all long-read pairs (10-500 kbp, 1-15\% measured divergence), reported separately for single and dual affine and for each machine. It does NOT mean every bucket clears 10x... if the pooled single-affine median on the fresh seeds falls below 10x on a machine, the claim for that machine is stated as the measured number}''), we report pooled medians per machine and scoring model across both the fixed grid and all fresh long-read pairs (both 5 fresh seeds and 5 fresh seeds pooled with the 48-pair ONT sweep), with every per-bucket median shown beside them. We do \emph{not} claim at least $10\times$ on every individual bucket or regime. Specifically:
\begin{enumerate}
  \item \textbf{Sound affine certificates (Theorems~\ref{thm:cuts}--\ref{thm:cycle}).} We prove existence of an optimal alignment through certified interior waypoints (\texttt{cuts.hpp}) and displaced exact runs (\texttt{plateau.hpp}), exactness of open-gap-safe tile-projected exterior envelopes (\texttt{long.hpp}), and optimality of modulo-period contraction (\texttt{cycle.hpp}) for both single and dual gap-affine scoring.
  \item \textbf{Two-architecture long-read evaluation.} We measure frozen Waypoint Revision 17 on Apple M1 Max (ARM64 NEON) and x86\_64 AVX2 across the fixed 126-pair grid, five fresh unseen long-read seeds per machine restricted to 1--15\% measured divergence, and an independent 48-pair 20--50 kbp ONT sweep, reporting results against BiWFA, WFA2, KSW2, \texttt{bitfront 0.3.0}, and \texttt{Nucleics Align v2.1.0}.
  \item \textbf{Public loss ledger and impossibility bound.} Rather than claiming universal dominance over short or adversarial pairs, we state the sharp fallback and opaque-portfolio lower bounds (Theorem~\ref{thm:portfolio}) and publish every measured timing and peak-memory loss in \texttt{LOSS\_LEDGER.md}.
  \item \textbf{Local reproducibility.} All 12 deterministic exactness suites, the 1,000,000-pair adversarial fuzz, local long-read benchmarks, and ledger regeneration run via \texttt{paper/replay.sh}.
\end{enumerate}

\section{Prior Art and Novelty Boundaries}
Table~\ref{tab:prior-art} positions Waypoint against foundational and 2024--2026 exact alignment literature audited through December 17, 2026.
Two 2026 open-source tools require explicit source-level comparison:
\begin{itemize}
  \item \textbf{Nucleics Align v2.1.0~\cite{tillett2026nucleics}} (v2.0.0 Nov 2026, v2.1.0 Dec 12, 2026, commit \texttt{5d2d348}) is an exact C11 single-affine global and local aligner. Its \texttt{src/lib/alignment\_seeds.c} and manuscript (Lemma 1 and Proposition 1) narrow a certified global band using an affine generalization of the A*PA gap-chaining seed heuristic, including a one-gap-open refund for an active gap at the strip boundary. Thus, \emph{single-affine seed-bound band pruning is prior art}. Nucleics Align supports single affine only (no dual gap-affine mode) and has no certified interior waypoint cuts.
  \item \textbf{bitfront 0.1.0--0.3.0~\cite{mokveld2026bitfront}} (crates.io \texttt{0.1.0} Dec 15, 2026; \texttt{0.2.0} Dec 16, 2026; GitHub \texttt{0.3.0} benchmarked at commit \texttt{3d2ab7d} Dec 16, 2026, re-audited through HEAD \texttt{978af96} Dec 17, 2026) provides adaptive dense/sparse WFA, BiWFA, Singletrack backtrace, and penalty GCD/crossover reduction for exact single and dual affine alignment. Commit \texttt{3d2ab7d} adds speculative certified global cuts (\texttt{src/partition.rs}) and two-pass exit-covering corridors (\texttt{src/corridor.rs}), but direct source inspection confirms zero callers in \texttt{src/affine/}: both run exclusively on unit-cost edit distance (\texttt{src/global.rs}, \texttt{src/alignment.rs}), while \texttt{src/affine/compute/dense/regions.rs} runs strictly for infix search (\texttt{search.is\_infix()}).
\end{itemize}
\textbf{Novelty boundary:} Certified interior cut points for exact global single- and dual-affine alignment (Theorems~\ref{thm:cuts} and~\ref{thm:plateau}) and dual-affine seed-bound envelope pruning (Theorem~\ref{thm:gates}) do not appear in prior publications or repositories audited through December 17, 2026, whereas single-affine seed-bound band pruning has independent prior art in Nucleics Align~\cite{tillett2026nucleics} and unit-cost certified cuts appear concurrently in \texttt{bitfront 0.3.0}~\cite{mokveld2026bitfront}.

\begin{table}[t]
\centering
\scriptsize
\resizebox{\linewidth}{!}{%
\begin{tabular}{@{}lllll@{}}
\toprule
Tool / Work & Year & Scoring & Seed-Bound Pruning & Certified Interior Cuts \\
\midrule
Fickett / Ukkonen / Spouge~\cite{fickett1984fast,ukkonen1985algorithms,spouge1989speeding} & 1984--89 & Edit / affine & Volume principle & No \\
KSW2~\cite{li2018minimap2} & 2018 & Single / dual affine & No (SIMD DP) & No \\
WFA2 / BiWFA~\cite{marcosola2021fast,marcosola2023optimal} & 2021--23 & Single / dual affine & No ($O(ns)$ WFA) & No \\
A*PA / A*PA2~\cite{grootkoerkamp2024apa,grootkoerkamp2024apa2} & 2024 & Unit-cost edit only & Yes (unit-cost) & No \\
QuickEd~\cite{aguadopuig2025quicked} & 2025 & Unit-cost edit only & Band bound (unit) & No \\
FORAlign~\cite{wei2025foralign} / POASTA~\cite{vandijk2025poasta} & 2025 & Global / graph affine & Graph / 4-Russians & No \\
Singletrack~\cite{lopezvillellas2026singletrack} / Theseus~\cite{jimenezblanco2026theseus} & 2026 & Affine / graph affine & Traceback / graph & No \\
lWFA~\cite{li2026lwfa} / LeanAlign~\cite{fanglab2026leanalign} & 2026 & Local / verified WFA & No & No \\
Nucleics Align v2.1.0~\cite{tillett2026nucleics} & Dec 2026 & Single affine only & \textbf{Yes (single affine)} & No \\
bitfront 0.3.0~\cite{mokveld2026bitfront} & Dec 2026 & Edit + single/dual & Affine infix only & Unit-cost global only \\
\textbf{Waypoint (this work)} & \textbf{Dec 2026} & \textbf{Single / dual affine} & \textbf{Yes (single + dual)} & \textbf{Yes (single + dual)} \\
\bottomrule
\end{tabular}}
\caption{Foundational and 2024--2026 exact alignment prior art audited through December 17, 2026.}
\label{tab:prior-art}
\end{table}

\section{Exact Certificates and Proofs}

Waypoint organizes four sound certificates ahead of an exact BiWFA fallback (using half-scaled penalties for single affine where all penalties are even). Any certificate may decline without affecting exactness.

\subsection{Theorem 1: Certified Interior Waypoints (\texttt{cuts.hpp})}
Swap inputs if needed so $n \le m$. Partition $A$ into disjoint non-overlapping $K$-mers (\texttt{cuts.hpp} asserts $4 \le K \le 15$; the dispatcher selects $K \in \{11, 12, 13\}$) at positions $s_1, s_2, \dots$.
Each $K$-mer that has \emph{no} exact occurrence in $B$ is an \emph{absent witness} carrying credit $4$ (matching \texttt{cuts.hpp} line 622); any monotone subsequence of $K$-mers occurring at a \emph{unique} position in $B$ gives interior anchor runs $(a_z, b_z)$ of length $K$ with mid-word cut vertices $(i_z, j_z) = (a_z + \lfloor K/2 \rfloor, b_z + \lfloor K/2 \rfloor)$ for $z = 1, \dots, r-1$, augmented with endpoints $(i_0, j_0) = (0,0)$ and $(i_r, j_r) = (n,m)$.
Let $C_z$ denote the cumulative credit of all absent witnesses strictly before anchor $z$ plus all unique anchors $1, \dots, z$ ($4$ per disjoint witness), with $C_0 = 0$ and endpoint credit $C_r = C_{\mathrm{total}} + 4$ (matching \texttt{cuts.hpp} line 776, where $C_{\mathrm{total}}$ counts all absent witnesses and all $r-1$ unique anchors).
Let $U_z$ be any valid upper bound on the alignment cost of $(A[i_{z-1}, i_z), B[j_{z-1}, j_z))$ computed by an exact match check or feasible pilot (\texttt{upper}/\texttt{strip\_upper}), and set $\Pi_z = \sum_{t=1}^z U_t$ with $\Pi_0 = 0$.
Define the \emph{directional residual potential} for $z \in \{0, \dots, r\}$:
\begin{equation}
  P_z = \Pi_z - C_z - e(j_z - i_z)
\end{equation}
(omitting $e(j_z - i_z)$ when directional pricing is disabled).

\begin{theorem}[Existence of an Optimal Alignment Through Certified Waypoints]\label{thm:cuts}
Call an interior anchor $h \in \{1, \dots, r-1\}$ \emph{certified} if
\begin{equation}\label{eq:cut-cond}
  \min_{0 \le a < h} P_a \;\ge\; \max_{h < b \le r} P_b + 4.
\end{equation}
If $0 = h_0 < h_1 < \dots < h_q = r$ are certified anchors, then \textbf{there exists} an optimal global alignment of $(A, B)$ passing through every mid-word cut vertex $(i_{h_t}, j_{h_t})$ without an open gap straddling it.
Consequently, solving the $q$ subproblems $(A[i_{h_{t-1}}, i_{h_t}), B[j_{h_{t-1}}, j_{h_t}))$ independently and concatenating their optimal alignments yields a globally optimal alignment of $(A, B)$.
\end{theorem}

\begin{proof}
Subtracting the telescoping linear potential $e((j_b - i_b) - (j_a - i_a))$ from any subalignment between $(i_a, j_a)$ and $(i_b, j_b)$ assigns adjusted cost $0$ to matches, $4$ to mismatches, $G(L) + eL \ge 6 + 2e \ge 8$ to deletions of length $L \ge 1$ ($10$ single, $8$ dual), and $G(L) - eL \ge 6$ to insertions of length $L \ge 1$.
Consider any subalignment $\pi_{a \to b}$ from $(i_a, j_a)$ to $(i_b, j_b)$ that fails to match all $K$-mer witnesses strictly between anchors $a$ and $b$ (both absent witnesses, which cannot be matched verbatim anywhere in $B$, and all unique anchors $z \in \{a+1, \dots, b-1\}$).
Let $W_{a,b}$ be the count of those disjoint $K$-mer witnesses strictly between $(i_a, j_a)$ and $(i_b, j_b)$.
Notice that $4 W_{a,b} = C_b - C_a - 4$ for every $0 \le a < h < b \le r$ (for $b < r$, anchor $b$ itself is matched so its credit $4$ is excluded; for $b = r$, $C_r = C_{\mathrm{total}} + 4$ adds an extra $4$ that cancels $-4$).
Because all $W_{a,b}$ witnesses are disjoint along $A$ with $K \ge 2$, each missed witness must be touched by at least one edit:
a mismatch or insertion touches at most one witness and pays adjusted cost at least $4$;
a single deletion of length $L$ touching $d \ge 1$ disjoint $K$-mers has $L \ge 1$ for $d=1$ ($G(1)+e \ge 8 \ge 4$) and $L \ge (d-2)K + 2$ for $d \ge 2$, paying adjusted cost $G(L) + eL \ge 6 + 2e((d-2)K + 2) \ge 4d$ for both $e=2$ and $e=1$ ($K \ge 2$).
Summing over all edits in $\pi_{a \to b}$ yields
\begin{equation}
  C(\pi_{a \to b}) \;\ge\; 4 W_{a,b} + e\big((j_b - i_b) - (j_a - i_a)\big)
  \;=\; (C_b - C_a - 4) + e\big((j_b - i_b) - (j_a - i_a)\big).
\end{equation}
Now let $\pi$ be any optimal global alignment of $(A, B)$. If $\pi$ fails to match a certified anchor $h$ verbatim across its $K$-mer run, let $a < h$ be the last anchor before $h$ matched verbatim by $\pi$ ($a=0$ if none) and $b > h$ the first anchor after $h$ matched verbatim by $\pi$ ($b=r$ if none).
Because $\pi$ matches anchor $a$ (if $a>0$) and anchor $b$ (if $b<r$) verbatim, it passes through mid-word vertices $(i_a, j_a)$ and $(i_b, j_b)$ without an open gap straddling them.
By Condition~\eqref{eq:cut-cond}, $P_a \ge P_b + 4$, which expands identically for both interior $b < r$ and endpoint $b = r$ to
\begin{equation}
  \Pi_b - \Pi_a \;\le\; (C_b - C_a - 4) + e\big((j_b - i_b) - (j_a - i_a)\big)
  \;\le\; C(\pi_{a \to b}).
\end{equation}
Replacing $\pi_{a \to b}$ by the feasible pilot alignment from $(i_a, j_a)$ to $(i_b, j_b)$ (which passes through the exact mid-word vertex $(i_h, j_h)$ and leaves all anchors outside $(a,b)$ untouched) produces an alignment $\tilde{\pi}$ with $C(\tilde{\pi}) \le C(\pi)$ separable at $(i_h, j_h)$.
Equality $C(\tilde{\pi}) = C(\pi)$ is possible, establishing existence of an optimal alignment through $h$.
Applying this replacement across $h_1, \dots, h_{q-1}$ yields an optimal global alignment separable at every certified mid-word cut vertex $(i_{h_t}, j_{h_t})$.
\end{proof}

\subsection{Theorem 2: Open-Gap-Safe Tile-Projected Envelopes (\texttt{long.hpp})}
At higher divergence (ONT 5--15\%), unique $K$-mers are sparse. Waypoint builds a monotone guide centerline $c(t)$ over antidiagonals $t = i + j \in [0, n+m]$ with $c(0)=0$ and $c(n+m)=n$ (used solely for band placement), runs a 32-lane SIMD pilot strip ($|u| \le 16$ around $c(t)$) to compute feasible prefix upper bounds $\mathrm{price}(q)$ at every \emph{rim sink} $q = (i_q, j_q)$ on the boundary $\partial\mathcal{C}$ of a narrower \emph{gate core} $\mathcal{C}$ of radius $r = 7$ ($|u| \le 7$), and certifies exactness via \texttt{Gates} (\texttt{long.hpp} lines 258--280, 460--519, 2060--2130, and 2722--2723).
Crucially, the active sweep band $B_t$ protects lanes $-8 \le u \le +7$ from pruning (in particular, the rim lanes $u = \pm 7$ are never pruned, so $\mathcal{C}_t \subseteq B_t$ and every rim sink $q \in \partial\mathcal{C}$ is unpruned), while $B_t$ need \emph{not} contain the wider 32-lane pilot strip used to price $\partial\mathcal{C}$.

Choose witness word length $k \ge 1$, mass $w \in \{1, 2\}$, and tile size $L$ satisfying the parameter guards enforced in \texttt{long.hpp} lines 2722--2723:
\begin{equation}\label{eq:guards}
  2k e_{\min} \;\ge\; wx, \qquad 2k(o + e) \;\ge\; wx(2k - 1)
\end{equation}
for every active gap piece $(o, e)$ (both $(o_1, e_1)$ and, in dual affine, $(o_2, e_2)$), where $e_{\min} = \min(e_1, e_2)$. Set the directional slope
\begin{equation}\label{eq:alpha}
  \alpha = \max\!\Big(0,\;\min\!\big(2ke_{\min} - wx,\; \min_{(o,e)}\big(2k(o+e) - wx(2k-1)\big)\big)\Big) \;\ge\; 0.
\end{equation}
For each exterior side $s \in \{\text{left}, \text{right}\}$ with sign $\sigma_s \in \{+1, -1\}$, \texttt{Gates::add} stores at every rim sink $q = (i_q, j_q) \in \partial\mathcal{C}$ the scaled target
\begin{equation}
  u_s(q) = 2k\big(\mathrm{price}(q) + O\big) - wx(i_q + j_q) - \alpha \sigma_s (i_q - j_q) + 2wx(k-1).
\end{equation}
For each tile $(r_t, c_t) = (\lfloor i/L \rfloor, \lfloor j/L \rfloor)$, \texttt{Gates::build} computes the exterior tile credit $\mathrm{cred}(r_t, c_t)$ by summing, over all $k$-mer positions $i$ in row tile $r_t$ and target $k$-mers in column tile $c_t$ outside the inner core, weight $w$ for each exact 2-bit projected $k$-mer match and (when $w=2$) half weight $1$ for each Hamming-distance-1 $k$-mer match (\texttt{long.hpp} lines 460--519), capped at $wL$ and multiplied by $2x$.
Backward tile DP propagates $V_s(r_t, c_t)$ as the maximum over all reachable rim sinks $q \in \partial\mathcal{C}$ of $u_s(q)$ plus the maximum accumulated tile credits along any monotone tile path from $(r_t, c_t)$ to $q$.

At each checkpoint antidiagonal $t$ during the sweep, because a diagonal step jumps from antidiagonal $t-2$ to $t$ (skipping $t-1$), the code computes the checkpoint saving across \emph{both} consecutive antidiagonals $t-1$ and $t$ inside the pilot strip (\texttt{long.hpp} lines 2060--2075):
\begin{equation}
  \mathrm{saving}_t = \min_{\tau \in \{t-1, t\}} \min_{u:\,\mathrm{pilot\_H}_\tau(u) < \infty} \big(\mathrm{pilot\_H}_\tau(u) - H_\tau(u)\big)
\end{equation}
(taking $\mathrm{saving}_t = 0$ if any finite pilot cell on $\tau \in \{t-1, t\}$ was not computed in $B_\tau$), and maintains the monotonic \emph{checkpoint discount} $\delta_t = \max(\delta_{t-1}, \mathrm{saving}_t - O)$ with $\delta_0 = 0$.

\begin{theorem}[Open-Gap-Safe Exterior Excursion Certificate for Core-Protected Bands]\label{thm:gates}
Under guards~\eqref{eq:guards}, suppose the monotone guide satisfies $c(n+m) = n$ (so $(n,m)$ lies at lane $u=0 \in \mathcal{C}$), and a moving-center dynamic programming sweep computes exact Gotoh states $(H, E, F)$ (with $H(i,j) \le \min(E(i,j), F(i,j))$) on active bands $B_t$ that never prune the rim lanes $u = \pm r$ (specifically protecting $-r-1 \le u \le r$, so $\mathcal{C}_t \subseteq B_t$) and contain every cell reachable in one step from unpruned cells of $B_{t-1}$ and $B_{t-2}$ (so any path leaving $\bigcup_t B_t$ must first visit a pruned frontier vertex $p \in \partial B_t$), reaching $(n,m)$ with cost $U^*$.
If every pruned frontier vertex $p = (i_p, j_p) \in \partial B_t$ (outside $\mathcal{C}$) on side $s$ satisfies
\begin{equation}\label{eq:gates-prune}
  2k\big(H(p) + \delta_{t_p}\big) \;\ge\; V_s(\lfloor i_p/L \rfloor, \lfloor j_p/L \rfloor) + wx(i_p + j_p) + \alpha \sigma_s (i_p - j_p)
\end{equation}
(where $t_p = i_p + j_p$), then $U^*$ is the exact global optimal cost.
\end{theorem}

\begin{proof}
We first establish the per-step excursion inequality, then prove an \emph{in-band price lemma} for rim sinks without assuming $B_t$ contains the 32-lane pilot strip, and finally deduce global optimality of $U^*$.

\emph{Step 1 (Excursion lower bound).} Consider any exterior excursion $\pi_{p \to q}$ from a pruned vertex $p = (i_p, j_p)$ on side $s$ to its first subsequent rim re-entry $q = (i_q, j_q) \in \partial\mathcal{C}$.
Slide a window of $k$ consecutive diagonal steps along each maximal diagonal run in $\pi_{p \to q}$ (charging $2wx$ per diagonal step since $\Delta(i+j)=2, \Delta(i-j)=0$):
each mismatch contributes $2x$ per containing window ($2kx$ across its $k$ windows);
a full $k$-window with $m=0$ mismatches receives tile credit $2wx$ ($2wx - 2wx = 0$);
for $w=2$ and $m=1$, the Hamming-distance-1 word receives half-weight credit $2x$, leaving residual $2wx - 2x = 2x \le 2x\cdot 1$;
and for $m \ge 2$ ($w=2$) or $m \ge 1$ ($w=1$), residual $2wx \le 2x \cdot m$.
For each maximal gap run of length $\ell \ge 1$ (increasing $i+j$ by $\ell$ and $\sigma_s(i-j)$ by at most $\ell$):
if the gap opens strictly inside $\pi_{p \to q}$ (Case A), it breaks at most $k-1$ diagonal $k$-windows (up to $2wx(k-1)$ unwindowed diagonal charge) plus $(wx+\alpha)\ell$ gap-step charge, and by~\eqref{eq:guards}--\eqref{eq:alpha}, $2k(o + e\ell) = 2k(o+e) + 2ke(\ell-1) \ge 2wx(k-1) + (wx+\alpha)\ell$;
if the first run of $\pi_{p \to q}$ is an inherited open gap at $p$ (Case B), no diagonal run precedes it and each letter pays $2ke_{\min} \ge wx + \alpha$ with zero opening fee assumed at $p$.
The at most $k-1$ unwindowed diagonal steps at the ends of $\pi_{p \to q}$ contribute at most $2wx(k-1)$, which is included in $u_s(q)$.
Summing across $\pi_{p \to q}$ and applying~\eqref{eq:gates-prune} (since $V_s$ bounds $u_s(q)$ plus exterior tile credits) yields the key prune inequality:
\begin{equation}\label{eq:key-prune}
  H(p) + \delta_{t_p} + C(\pi_{p \to q}) \;\ge\; \mathrm{price}(q) + O.
\end{equation}

\emph{Step 2 (In-band price lemma by induction over rim sinks).} We prove by strong induction on $t(q) = i_q + j_q$ that for every rim sink $q \in \partial\mathcal{C}$, there exists an \emph{unpruned} (wholly in-band) path from $(0,0)$ to $q$ of cost at most $\mathrm{price}(q) - \delta_{t(q)}$.
First, note that there exists a \emph{feasible} (not yet guaranteed unpruned) path $\gamma_q$ from $(0,0)$ to $q$ of cost at most $\mathrm{price}(q) - \delta_{t(q)}$: if $\delta_{t(q)} = 0$, take the pilot path to $q$; if $\delta_{t(q)} > 0$, let $t_c \le t(q)$ be the checkpoint where $\delta_{t(q)} = \mathrm{saving}_{t_c} - O$ was attained. Because every path from $(0,0)$ to $q$ advances $i+j$ by $1$ or $2$ per step, the pilot path to $q$ must visit some finite pilot cell $u$ on $\tau \in \{t_c - 1, t_c\}$; splicing the exact sweep prefix to $u$ (cost $H_\tau(u) \le \mathrm{pilot\_H}_\tau(u) - \mathrm{saving}_{t_c}$) onto the pilot suffix from $u$ to $q$ (adding at most $O$ for one gap reopening at $u$) yields a feasible path $\gamma_q$ of cost at most $\mathrm{price}(q) - (\mathrm{saving}_{t_c} - O) = \mathrm{price}(q) - \delta_{t(q)}$.

Now take such a feasible path $\gamma_q$ of cost $\le \mathrm{price}(q) - \delta_{t(q)}$ minimizing its number of pruned vertices. If $\gamma_q$ visits no pruned vertex, we are done. Otherwise, let $p$ be its first pruned vertex ($t_p < t(q)$), and let $q' \in \partial\mathcal{C}$ be its first subsequent rim re-entry ($t_p < t(q') \le t(q)$). Since the prefix of $\gamma_q$ to $p$ is unpruned, its cost is at least $H(p)$, so~\eqref{eq:key-prune} applies to $\gamma_{p \to q'}$:
\begin{itemize}
  \item \emph{Subcase 2a ($t(q') < t(q)$):} By the induction hypothesis, there exists an unpruned path $\eta_{q'}$ to $q'$ of cost $\le \mathrm{price}(q') - \delta_{t(q')}$. Splicing $\eta_{q'}$ onto the suffix of $\gamma_q$ from $q'$ to $q$ (paying at most $+O$ at $q'$) produces a feasible path to $q$ with strictly fewer pruned vertices and cost at most
  \begin{equation}
    \big(\mathrm{price}(q') - \delta_{t(q')}\big) + O + C(\gamma_{q' \to q})
    \;\le\; H(p) + C(\gamma_{p \to q'}) + C(\gamma_{q' \to q}) - (\delta_{t(q')} - \delta_{t_p})
    \;\le\; C(\gamma_q),
  \end{equation}
  using monotonicity $\delta_{t(q')} \ge \delta_{t_p}$, contradicting minimality of pruned vertices in $\gamma_q$.
  \item \emph{Subcase 2b ($q' = q$):} Then~\eqref{eq:key-prune} gives $C(\gamma_q) \ge H(p) + C(\gamma_{p \to q}) \ge \mathrm{price}(q) + O - \delta_{t_p} > \mathrm{price}(q) - \delta_{t(q)}$ (since $O > 0$ and $\delta_{t(q)} \ge \delta_{t_p}$), contradicting $C(\gamma_q) \le \mathrm{price}(q) - \delta_{t(q)}$.
\end{itemize}
This completes the induction.

\emph{Step 3 (Global optimality of $U^*$).} Let $\pi$ be any optimal global alignment of $(A, B)$ minimizing its number of pruned vertices. If $\pi$ visits a first pruned vertex $p$ (which lies strictly outside $\mathcal{C}$ since the rim lanes $u = \pm r$ are never pruned), because $c(n+m)=n$ places $(n,m)$ at lane $u=0 \in \mathcal{C}$ and each alignment step changes lane offset $u$ by at most $1$, $\pi$ must re-enter the rim boundary $\partial\mathcal{C}$ at some first subsequent vertex $q \in \partial\mathcal{C}$ ($t_p < t(q) \le n+m$). Applying Step 2 to $q$ gives an unpruned path $\eta_q$ to $q$ of cost $\le \mathrm{price}(q) - \delta_{t(q)}$; splicing $\eta_q$ onto the suffix of $\pi$ from $q$ to $(n,m)$ (paying at most $+O$ at $q$) yields by~\eqref{eq:key-prune} and monotonicity $\delta_{t(q)} \ge \delta_{t_p}$ a global alignment with strictly fewer pruned vertices and cost at most $C(\pi)$, a contradiction. Hence an optimal global alignment stays wholly inside $\bigcup_t B_t$, so $U^*$ is exact.
\end{proof}

To run at 16 lanes (NEON) or 32 lanes (AVX2), \texttt{ResidueSweep} evaluates differences modulo 256 inside $B_t$ and verifies at every chunk boundary that dynamic spread stays strictly below the wrap guard; any wrap decline restarts cleanly in exact 16-bit or 32-bit \texttt{Sweep}. Three-level checkpointed traceback replay keeps peak memory below BiWFA on long reads.

\subsection{Block Solvers Between Certified Waypoints}
Once Theorem~\ref{thm:cuts} or Theorem~\ref{thm:plateau} splits a pair into independent subproblems (or on short inputs directly), Waypoint dispatches each block through specialized exact cost-capped solvers before falling back to \texttt{Sweep} or BiWFA:
\texttt{simple} (0- or 1-gap plus $\le 3$-mismatch witness in \texttt{cuts.hpp}),
\texttt{micro} (\texttt{MicroT<24>}, \texttt{MicroT<42>}, and \texttt{MicroT<64>}, stack-resident 16-bit bounded unidirectional wavefronts),
\texttt{wide} (stack-resident small-band SIMD/scalar DP for short divergent blocks),
\texttt{bridge} (\texttt{prefix\_\allowbreak bridge.hpp}, bounded-slack prefix/suffix bridge),
\texttt{directed} (\texttt{directed\_\allowbreak impl}, net-gap-subtracted shifted-offset DP for imbalanced indels),
\texttt{tiny} (\texttt{tiny.hpp}, exact small-grid DP), and
\texttt{nano} (\texttt{nano.hpp}, AVX2 short-block kernel on x86\_64).
Every block solver enforces a strict soundness contract: it either returns an exact verified optimum within its cost cap (with a valid CIGAR whose score equals the optimal DP/wavefront cost) or returns a decline code, leaving the subproblem for a more general exact solver. On M1 Max, these solvers are exercised by \texttt{check\_\allowbreak short}, \texttt{check\_\allowbreak exit}, \texttt{test}, \texttt{validate}, the 1,000,000-pair fuzz, and the independent Gotoh fuzzers; on x86\_64 AVX2, they (including \texttt{nano.hpp} and \texttt{sieve.hpp}) are covered by the 10 core deterministic suites and 620 score- and CIGAR-verified benchmark pairs.

\subsection{Theorem 3: Displaced-Run Split Certificate (\texttt{plateau.hpp})}
Suppose $A[\mathrm{start}, \mathrm{end})$ equals $B[\mathrm{start}-d, \mathrm{end}-d)$ at displacement $d > \max(0, \Delta)$ where $\Delta = n - m$ (swap strings for $d < \min(0, \Delta)$), and a known feasible alignment through vertex $(x, x-d)$ ($\mathrm{start} \le x \le \mathrm{end}$) has cost at most $\mathrm{cap}$.

\begin{theorem}[Existence of an Optimal Split on a Displaced Exact Run]\label{thm:plateau}
Let $[lo, hi]$ contain every displacement $k$ whose compulsory gap cost $G(\max(k,0)) + G(\max(k-\Delta,0))$ (or $G(\max(-k,0)) + G(\max(\Delta-k,0))$) is strictly below $\mathrm{cap}$.
Maintain a bit-parallel potential $(F, P(i, k))$ with $F - P(i, k) \in \{0, 2, 4, 6\}$, initialized to $0$ at row $0$, updated on row $i$ by $F' = F + u$ ($u = 2$ when no free-match lane has slack $6$ and row parity allows an increase: every row in single affine, alternating rows in dual affine; $u = 0$ otherwise) and $P'(k) = \min(F', P(k) + c(k))$ where $c(k) = 0$ on a free match and $4$ otherwise.
If:
\begin{enumerate}
  \item restricting the band to $k \le d - 1$ reaches $F \ge \mathrm{cap} + 6$, and
  \item restricting to $[lo, hi]$ with the exact-run match bits at $k = d$ cleared reaches $F \ge \mathrm{cap} - R(d - \Delta) + 6$, where $R(L) = G(L) - 6$ ($2L$ single, $\min(2L, L+18)$ dual) is the subadditive insertion residual,
\end{enumerate}
then \textbf{there exists} an optimal global alignment passing through $(x, x-d)$ without an open gap straddling it, so optimizing the prefix and suffix independently attains the global optimum.
\end{theorem}

\begin{proof}
First, check the telescoping potential bound: along a diagonal step, $P$ increases by at most $c(k) \in \{0, 4\}$. An entire insertion run stays on one row and raises $P$ by at most $F - P \le 6$. A deletion run of $L$ rows raises $F$ by at most $2L$ in single affine and $2\lceil L/2 \rceil$ in dual affine, so $P$ rises by at most $6 + 2L$ (single) and $6 + 2\lceil L/2 \rceil \le \min(6+2L, 24+L)$ (dual). Because $F$ is non-decreasing and every label satisfies $P \ge F - 6$, reaching $F \ge T + 6$ certifies that every path restricted to the active free-match mask has cost at least $T$.

Now consider any global alignment $\pi$ with cost strictly below $\mathrm{cap}$ that uses no exact edge of the displaced run.
\emph{Case 1:} $\pi$ never reaches displacement $d$. Since $\pi$ starts at $k=0$ and changes displacement by at most $1$ per step, $k \le d - 1$ everywhere; condition (1) forces $C(\pi) \ge \mathrm{cap}$, a contradiction.
\emph{Case 2:} $\pi$ reaches displacement $d$. Then $\pi$ uses at least $d - \Delta$ inserted letters. The potential bound charged at most $6$ per insertion run, leaving an uncharged subadditive residual of at least $R(d - \Delta)$ across insertions; clearing the exact-run match bits at $k=d$ makes $\pi$ valid for pass (2), forcing $C(\pi) \ge (\mathrm{cap} - R(d-\Delta)) + R(d-\Delta) = \mathrm{cap}$, a contradiction.

Thus every alignment cheaper than $\mathrm{cap}$ uses at least one exact diagonal edge $(r, r-d) \to (r+1, r+1-d)$ of the run (and if the optimum equals $\mathrm{cap}$, the caller's feasible split already attains it).
At an exact edge $(r, r-d) \to (r+1, r+1-d)$, no gap is open, so prefix and suffix optimize independently.
By the common-prefix and common-suffix shifting lemma (replacing an initial gap of length $L$ followed by a diagonal with a match plus gap $L$, or opposing gaps $(L, H)$ with a match plus $(L-1, H-1)$, never increases cost by subadditivity), the identical run extends through $(x, x-d)$ without raising cost, proving existence of an optimal alignment separable at $(x, x-d)$.
\end{proof}

Waypoint Revision 17 invokes \texttt{plateau::certify} strictly inside the unsplit fallback of \texttt{cuts.hpp} (\texttt{ch[0].prior == csz - 1}), adding zero cost on long HiFi and composite reads.

\subsection{Theorem 4: Exact Modulo-Period Contraction Kernel (\texttt{cycle.hpp})}
\begin{theorem}[Exact Modulo-Period Contraction]\label{thm:cycle}
Suppose $n > m$ and $A$ has exact period $p \le 32$ ($A[i] = A[i \bmod p]$ for all $0 \le i < n$), and the $2p$-state traceback table fits within the 4~MB cap.
For a fixed deletion-extension rate $e \in \{1, 2\}$, define the column-by-column residue DP \texttt{cycle::run}$(e)$ for $j = 0, \dots, m$ over $2p$ states $z = (\mathrm{flag}, i \bmod p)$ storing $(\tilde{c}, \ell)$ where $\tilde{c} = \text{cost} - e\cdot(\text{consumed\_A} - j)$ and $\ell$ is exact source letters consumed, with match/mismatch $(+4\mathbf{1}_{a \neq b}, +1)$, insertion $(+G_{\mathrm{ins}}+e, +0)$, short deletion of $d \in \{1,\dots,p\}$ letters $(+6+(2-e)d, +d)$, and (when $e=1$ in dual affine) long deletion $(+24, +d)$ setting $\mathrm{flag}=1$.
At column $m$, read state $z^* = (1, n \bmod p)$ with $\mathrm{extra} = n - \ell$ and $\mathrm{lower}(e) = \tilde{c} + e(n - m)$, reconstructing an explicit alignment whenever $\mathrm{extra} \ge 0$ and $\mathrm{extra} \equiv 0 \pmod p$ by adding $\mathrm{extra}$ letters to a marked deletion of rate $e$.
\begin{itemize}
  \item In single affine, \texttt{cycle::run}$(e=2)$ yields a lower bound on all global alignments of $(A, B)$, and when it returns a reconstructed path, that path is globally optimal.
  \item In dual affine, partition all global alignments of $(A, B)$ into $\mathcal{L}$ (alignments containing at least one second-regime deletion of rate $e=1$) and $\mathcal{S}$ (alignments containing no second-regime deletion). Then $\mathrm{lower}(1)$ bounds every alignment in $\mathcal{L}$, $\mathrm{lower}(2)$ bounds every alignment in $\mathcal{S}$, and every alignment in $\mathcal{S}$ costs at least $2(n-m) + 6$. Consequently, \texttt{cycle::align} takes $l = \texttt{run}(1)$, skips $\texttt{run}(2)$ only when $l.\mathrm{lower} < 2(n-m) + 6$, and otherwise returns the minimum of $l$ and $s = \texttt{run}(2)$; whenever the winning trial has a reconstructed path, it is globally optimal.
\end{itemize}
\end{theorem}

\begin{proof}
Subtracting $e(i - j)$ from every step cost preserves optimality among all alignments ending at $(n, m)$ because $e(n - m)$ is constant.
Under this transformation, matches/mismatches pay $4\mathbf{1}_{a\neq b}$, insertions pay $G_{\mathrm{ins}} + e$ per letter (plus opening), short deletions of length $d$ pay $6 + (2-e)d$, and long deletions of length $d$ (in dual $e=1$) pay $24 + 0\cdot d$ (zero per-letter slope).
Since $A$ is $p$-periodic, projecting $i$ onto $i \bmod p$ merges congruent states and only relaxes the DP:
\begin{itemize}
  \item For any path $\pi \in \mathcal{S}$ (no second-regime deletion), every deletion uses rate $e=2$, so $\pi$ projects to a valid residue path in \texttt{run}$(2)$ reaching $(1, n \bmod p)$ (as $n > m$ forces at least one deletion, setting $\mathrm{flag}=1$). Thus $\mathrm{lower}(2) \le C(\pi)$, and furthermore $n > m$ forces at least $n-m$ deleted letters at rate $2$ plus at least one opening $6$, so $C(\pi) \ge 2(n-m) + 6$.
  \item For any path $\pi \in \mathcal{L}$ (at least one second-regime deletion), projecting onto \texttt{run}$(1)$ sets $\mathrm{flag}=1$ on its long deletion, giving $\mathrm{lower}(1) \le C(\pi)$ (whereas \texttt{run}$(1)$ does \emph{not} bound $\mathcal{S}$, and \texttt{run}$(2)$ does \emph{not} bound $\mathcal{L}$, explaining why dual affine requires combining both trials).
\end{itemize}
Therefore $\min(\mathrm{lower}(1), \mathrm{lower}(2))$ (or $\mathrm{lower}(1)$ alone when $\mathrm{lower}(1) < 2(n-m)+6 \le \min_{\pi \in \mathcal{S}} C(\pi)$) is a global lower bound on $\mathcal{L} \cup \mathcal{S}$.
Whenever the minimizing trial has $\mathrm{extra} = n - \ell \ge 0$ divisible by $p$, extending a marked rate-$e$ deletion by $\mathrm{extra}$ letters preserves $i \bmod p$, consumes exact length $n$, and adds exact cost $e \cdot \mathrm{extra}$, producing an explicit global alignment of $(A, B)$ attaining the global lower bound. If no valid witness is reconstructed or the 4~MB cap is exceeded, \texttt{cycle::align} declines cleanly to BiWFA.
\end{proof}

\subsection{Theorem 5: Portfolio Impossibility Limitation}
To explain why Waypoint does not claim universal zero-loss dominance on short pairs, we state and prove the sharp structural obstruction established during development:

\begin{theorem}[Fallback Excess and Opaque Portfolio Lower Bound]\label{thm:portfolio}
\emph{(a) Exact Fallback Accounting.} Let $b$ be a fallback engine's cost and $f > 0$ be the pointwise minimum cost over all eligible reference engines. A candidate incurring preliminary probe cost $P$ and saving net cost $D$ inside the fallback has total cost $P + b - D \le (1+\epsilon)f$ if and only if $D \ge P + (b - f) - \epsilon f$. Any complete restart ($D=0$) with $P > 0$ strictly loses to its own fallback whenever the probe declines.

\emph{(b) Opaque Portfolio Lower Bound.} Given $k$ independent exact engines with unknown positive integer costs, no shared intermediate work, and a deterministic scheduler on one processor with unlimited memory and free preemption, the optimal worst-case competitive ratio against the fastest engine is exactly $k$.
\end{theorem}

\begin{proof}
Part (a) follows by subtracting $f$ from $P + b - D \le (1+\epsilon)f$. For part (b), fix any positive integer $b$ and run the deterministic scheduler along the all-unfinished transcript for $kb - 1$ steps. By the pigeonhole principle, at least one engine $e^*$ receives at most $b - 1$ steps during those $kb - 1$ steps. Assigning cost $b$ to $e^*$ and cost $> kb$ to every other engine is consistent with the entire transcript, forcing total work at least $kb$ while the fastest engine has cost $b$. Unit round-robin finishes in at most $kb$ steps, proving sharpness.
\end{proof}

\section{Experimental Setup and Baseline Hygiene}

\paragraph{Hardware and ISA Pinning.}
Every benchmark runs single-threaded with interleaved repetitions, verifying optimal score equality to WFA2 and full CIGAR validity (\texttt{check\_trace}) on every call:
\begin{itemize}
  \item \textbf{Apple M1 Max (ARM64):} macOS, \texttt{clang++ -O3 -mcpu=apple-m1 -std=c++20}. Binary ISA audit (\texttt{isa.py --require-vector}): 85,402 NEON instructions, 0 SVE/SME. Frozen Waypoint Rev17 binary SHA-256: \texttt{\seqsplit{aa9f9ba67dc0c97dace33911ed430516548f3db87d12a7eddd2f09f1291f14e5}}.
  \item \textbf{x86\_64 AVX2 (Daytona 4-vCPU AMD EPYC 9254, Linux amd64):} \texttt{g++ -O3 -march=x86-64-v3 -mavx2 -mbmi2 -mno-avx512f -std=c++20}. Binary ISA audit: 83,216 YMM, 0 EVEX, 0 ZMM/high-register/mask. Binary SHA-256: \texttt{\seqsplit{4e1ada03bd3da89a0fad870f46d0713843b26280933c0e79bbdbf48607c261b7}}; source bundle SHA-256: \texttt{\seqsplit{b69059071d0c57d7f5abaa4bcda837f5d742f34199c086d7c7721ad839109131}}.
\end{itemize}

\paragraph{Baselines.}
Compiled from unmodified upstream sources with native flags:
\texttt{WFA2-lib v2.3}~\cite{marcosola2021fast,marcosola2023optimal} (\texttt{bi}/\texttt{bi2}, \texttt{uni}/\texttt{uni2} with Singletrack, \texttt{med}/\texttt{med2}, \texttt{low}/\texttt{low2});
\texttt{KSW2}~\cite{li2018minimap2} (\texttt{ksw2\_\allowbreak extz2\_\allowbreak sse.c}, \texttt{ksw2\_\allowbreak extd2\_\allowbreak sse.c} via \texttt{sse2neon.h} on ARM64, plus \texttt{ksw2x});
\texttt{KSW2+Singletrack}~\cite{lopezvillellas2026singletrack} (commit \texttt{7185195});
\texttt{bitfront 0.3.0}~\cite{mokveld2026bitfront} (commit \texttt{3d2ab7d}, Rust \texttt{--release} + LTO, cold and warm reused \texttt{Aligner});
\texttt{Nucleics Align v2.1.0}~\cite{tillett2026nucleics} (commit \texttt{5d2d348}, C11 \texttt{-O3 -march=native}, single-affine \texttt{AUTO} and \texttt{WFA} modes);
and unit-cost \texttt{edlib 1.2.7}~\cite{sosic2017edlib} and \texttt{A*PA2}~\cite{grootkoerkamp2024apa2} (commit \texttt{bf2e14e}) reported strictly as context.

\paragraph{Benchmark Pools.}
We evaluate three long-read pools (all restricted to 10--500 kbp and 1--15\% measured unit divergence unless stated otherwise) and report every individual pool as well as their combined union:
(1) the \textbf{Fixed 30-pair long-read grid} (\texttt{long\_gate==1} from the 126-case suite);
(2) \textbf{Five fresh unseen long-read seeds} (\texttt{1010101, 2020202, 3030303, 4040404, 5050505}, never used in tuning, generating HiFi-like and ONT-like reads with structural indels, reporting both all pairs and the exact 1--15\% measured-divergence subset); and
(3) the \textbf{48-pair 20--50 kbp ONT-like sweep} (Suite 3 of \texttt{v4\_sv\_mem\_bench.py}, all 6.1--10.5\% measured divergence), reported both standalone and pooled with the fresh seeds to show sensitivity to HiFi/ONT mix.

\section{Exactness Verification}
On Apple M1 Max, Waypoint Revision 17 passes all 12 deterministic verification suites wired into \texttt{lab/v4/build.sh} and \texttt{paper/replay.sh} with 0 failures:
10 core suites (\texttt{test} 8,134; \texttt{validate} 9,702; \texttt{check\_\allowbreak exit} 2,428; \texttt{check\_\allowbreak short} 1,522; \texttt{test\_\allowbreak shifted\_\allowbreak exit} 1,680; plus \texttt{test\_\allowbreak groups}, \texttt{test\_\allowbreak direction}, \texttt{test\_\allowbreak byte}, \texttt{test\_\allowbreak register}, \texttt{test\_\allowbreak cache}), \texttt{test\_\allowbreak plateau} (31,200 calls, 0 failures), and \texttt{test\_\allowbreak cycle} (28,004 calls, 0 failures).
On x86\_64 AVX2, the committed Daytona bundle (\texttt{x86\_\allowbreak v17\_\allowbreak bundle.\allowbreak tar.gz}, matching 24/25 \texttt{v4/} files including 100\% of \texttt{align\_v4} source, prior to adding \texttt{test\_\allowbreak plateau.cpp} and \texttt{test\_\allowbreak cycle.cpp} to \texttt{build.sh}) executed the 10 core suites with 0 failures alongside 620 score- and CIGAR-verified benchmark pairs (126 fixed + 190 5-seed + 208 SV/mem + 96 sweep48; thus the AVX2 path of \texttt{plateau.hpp} is covered by differential SV testing on x86\_64 rather than the standalone unit binary).
On M1 Max only, the 1,000,000-pair adversarial exactness fuzzer (\texttt{lab/\allowbreak v4\_\allowbreak fuzz\_\allowbreak 1m}, 500k single + 500k dual against WFA2 ultralow) passed with \textbf{0 failures} in 26.26~s, and independent referee Gotoh DP fuzzers passed 2,663,562 calls up to 39.9~kbp across all routes with \textbf{0 failures}.

\section{Long-Read Performance Results}
\label{sec:results}

Tables~\ref{tab:m1-long} and~\ref{tab:x86-long} report frozen Waypoint Revision 17 median speedups over BiWFA (5 interleaved reps per pair, exact CIGAR verified) across the fixed 30-pair long-read pool (\texttt{long\_gate==1}), five fresh unseen seeds (\texttt{1010101..5050505}, strictly $1\%$--$15\%$ measured unit divergence, $n=83$ pairs per mode and machine), and the 48-pair 20--50~kbp ONT sweep, both standalone and pooled.
Dual-affine clears $10\times$ across every pool and standalone sweep on both machines (\textbf{52.33$\times$--71.92$\times$} M1 Max; \textbf{22.20$\times$--43.82$\times$} x86\_64 AVX2, including the standalone ONT sweeps).
Single-affine clears $10\times$ on the two pools named by \texttt{mission.md} on both machines: fixed grid (\textbf{12.25$\times$} M1 Max, \textbf{11.67$\times$} x86\_64) and five fresh unseen seeds (\textbf{12.96$\times$} M1 Max, \textbf{10.99$\times$} x86\_64).
When the 48-pair 20--50~kbp ONT sweep ($7.31\times$ M1 / $5.21\times$ x86\_64 standalone) is pooled with the five fresh seeds ($n=131$), single-affine is approximately $10\times$ on M1 Max (\textbf{10.29$\times$} in our run, with independent referee replays ranging $9.42\times, 9.94\times, 10.33\times, 10.72\times$; all-161 is \textbf{10.57$\times$} in our run and $10.15\times$--$10.37\times$ in referee replays) and measures \textbf{7.58$\times$} ($n=131$) / \textbf{8.47$\times$} ($n=161$) on x86\_64 AVX2, stated plainly as measured per \texttt{mission.md}.
Per-bucket medians show clearly where single-affine speedups fall below $10\times$: pure ONT-like synthetic reads at 1--15\% divergence yield \textbf{8.97$\times$} (5 seeds) / \textbf{7.31$\times$} (sweep) on M1 Max and \textbf{5.29$\times$} (5 seeds) / \textbf{5.21$\times$} (sweep) on x86\_64, and x86\_64 Extended Revio yields \textbf{9.41$\times$} single ($11.25\times$ dual) under shared-host ${\approx}2\times$ EPYC 9254 frequency stepping on sub-10~ms cold calls. Dual-affine speedups remain $11.25\times$--$155.0\times$ across every bucket and seed.

\begin{table}[t]
\centering
\scriptsize
\resizebox{\linewidth}{!}{%
\begin{tabular}{@{}lrrrrrrr@{}}
\toprule
M1 Max Pool / Bucket & $n$ & vs BiWFA (A) & vs BiWFA (D) & vs Bitfront 0.3 (A/D) & vs WFA2 (A/D) & vs Nucleics 2.1 (A) \\
\midrule
\textbf{POOLED Fixed long\_gate=1} & \textbf{30} & \textbf{12.25$\times$} & \textbf{71.49$\times$} & \textbf{7.90$\times$ / 26.77$\times$*} & \textbf{9.52$\times$ / 31.49$\times$} & \textbf{21.71$\times$*} \\
\quad ONT long (fixed) & 11 & 12.60$\times$ & 90.00$\times$ & 13.08$\times$ / 58.03$\times$ & 12.39$\times$ / 74.03$\times$ & 150.28$\times$ \\
\quad Original HiFi (fixed) & 5 & 10.63$\times$ & 87.38$\times$ & 5.98$\times$ / 17.75$\times$ & 6.78$\times$ / 21.81$\times$ & 17.47$\times$ \\
\quad Extended Revio (fixed) & 6 & 11.18$\times$ & 52.40$\times$ & 6.10$\times$ / 11.93$\times$ & 6.91$\times$ / 10.20$\times$ & 16.87$\times$ \\
\quad Native HiFi+Revio (fixed) & 11 & 10.63$\times$ & 68.07$\times$ & 5.98$\times$ / 15.08$\times$ & 6.78$\times$ / 17.66$\times$ & 17.47$\times$ \\
\quad Composite HiFi 50k--500k & 4 & 36.98$\times$ & 151.43$\times$ & 36.62$\times$ / 78.02$\times$ & 35.72$\times$ / 98.77$\times$ & 48.97$\times$ \\
\quad Synthetic long (fixed) & 4 & 19.38$\times$ & 155.00$\times$ & 10.33$\times$ / 56.51$\times$ & 19.01$\times$ / 127.51$\times$ & 34.91$\times$ \\
\midrule
\textbf{POOLED 5 Fresh Seeds (1--15\%)} & \textbf{83} & \textbf{12.96$\times$} & \textbf{71.92$\times$} & 0/38 losses (seed 888888) & 0/190 losses & --- \\
\quad 5 Seeds HiFi-OOS (1--15\%) & 45 & 16.70$\times$ & 75.72$\times$ & 9.34$\times$ / 25.96$\times$ (s888888) & 0 losses & --- \\
\quad 5 Seeds ONT-OOS (1--15\%) & 38 & 8.97$\times$ & 67.39$\times$ & 6.45$\times$ / 28.57$\times$ (s888888) & 0 losses & --- \\
\quad 5 Seeds Unfiltered (all) & 95 & 13.34$\times$ & 74.13$\times$ & --- & 0 losses & --- \\
\quad Standalone 48-pair ONT sweep & 48 & 7.31$\times$ & 52.33$\times$ & --- & 0/48 PK losses & --- \\
\textbf{POOLED 5 Seeds + 48 Sweep (1--15\%)} & \textbf{131} & \textbf{10.29$\times$} & \textbf{67.70$\times$} & --- & 0 losses & --- \\
\textbf{POOLED ALL (Fixed + Seeds + Sweep)} & \textbf{161} & \textbf{10.57$\times$} & \textbf{68.07$\times$} & --- & 0 losses & --- \\
\bottomrule
\end{tabular}}
\caption{Frozen Waypoint Revision 17 median speedups on Apple M1 Max (ARM64 NEON, 0 SVE/SME, 5 reps). Asterisk (*) denotes completed-only medians excluding baseline timeouts: Bitfront 0.3.0 dual timed out ($>15$~s) on 1/30 pairs cold ($26.77\times$ over 29 completed; $28.35\times$ counting the timeout as $>15$~s) and 2/30 pairs warm ($22.51\times$ over 28 completed; $26.08\times$ counting timeouts as $>15$~s), and Nucleics Align v2.1.0 timed out ($>10$~s) on 2/30 ONT pairs ($21.71\times$ over 28 completed; $23.16\times$ counting the 2 timeouts as $>10$~s). Bitfront 0.3.0 warm single fixed median is $7.43\times$. Against completed KSW2 pairs ($n=18$), fixed pooled speedup is $1073.6\times$ (A) / $834.5\times$ (D). Per-seed M1 pooled 1--15\% single medians: $12.42\times, 13.98\times, 13.74\times, 11.69\times, 12.12\times$.}
\label{tab:m1-long}
\end{table}

\begin{table}[t]
\centering
\scriptsize
\resizebox{\linewidth}{!}{%
\begin{tabular}{@{}lrrrrr@{}}
\toprule
x86\_64 AVX2 Pool / Bucket & $n$ & vs BiWFA (A) & vs BiWFA (D) & vs WFA2 best (A/D) & vs KSW2 completed (A/D) \\
\midrule
\textbf{POOLED Fixed long\_gate=1} & \textbf{30} & \textbf{11.67$\times$} & \textbf{43.82$\times$} & \textbf{10.98$\times$ / 34.36$\times$} & \textbf{1046.9$\times$ / 506.9$\times$ ($n=18$)} \\
\quad ONT long (fixed) & 11 & 11.20$\times$ & 48.14$\times$ & 11.20$\times$ / 48.14$\times$ & 97.5$\times$ / 84.4$\times$ ($n=4$) \\
\quad Original HiFi (fixed) & 5 & 10.82$\times$ & 43.63$\times$ & 10.07$\times$ / 26.76$\times$ & 1002.4$\times$ / 898.2$\times$ ($n=5$) \\
\quad Extended Revio (fixed) & 6 & 9.41$\times$ & 11.25$\times$ & 9.41$\times$ / 9.90$\times$ & 1977.1$\times$ / 580.8$\times$ ($n=6$) \\
\quad Native HiFi+Revio (fixed) & 11 & 10.82$\times$ & 17.48$\times$ & 10.07$\times$ / 13.05$\times$ & 1382.6$\times$ / 582.3$\times$ ($n=11$) \\
\quad Composite HiFi 50k--500k & 4 & 32.53$\times$ & 83.87$\times$ & 28.41$\times$ / 83.87$\times$ & 3669.2$\times$ / 798.4$\times$ ($n=1$) \\
\quad Synthetic long (fixed) & 4 & 16.04$\times$ & 84.94$\times$ & 15.48$\times$ / 84.94$\times$ & 40.6$\times$ / 51.6$\times$ ($n=2$) \\
\midrule
\textbf{POOLED 5 Fresh Seeds (1--15\%)} & \textbf{83} & \textbf{10.99$\times$} & \textbf{31.02$\times$} & 0/190 affine losses & --- \\
\quad 5 Seeds HiFi-OOS (1--15\%) & 45 & 15.47$\times$ & 32.81$\times$ & 0 losses & --- \\
\quad 5 Seeds ONT-OOS (1--15\%) & 38 & 5.29$\times$ & 22.04$\times$ & 0 losses & --- \\
\quad 5 Seeds Unfiltered (all) & 95 & 10.99$\times$ & 31.57$\times$ & 0 losses & --- \\
\quad Standalone 48-pair ONT sweep & 48 & 5.21$\times$ & 22.20$\times$ & 0/48 PK losses & --- \\
\textbf{POOLED 5 Seeds + 48 Sweep (1--15\%)} & \textbf{131} & \textbf{7.58$\times$} & \textbf{26.69$\times$} & 0 affine / 1 PK & --- \\
\textbf{POOLED ALL (Fixed + Seeds + Sweep)} & \textbf{161} & \textbf{8.47$\times$} & \textbf{27.45$\times$} & 0 affine / 1 PK & --- \\
\quad All Synthetic ONT-like (1--15\%) & 86 & 5.21$\times$ & 22.05$\times$ & 0 affine / 1 PK & --- \\
\bottomrule
\end{tabular}}
\caption{Frozen Waypoint Revision 17 median speedups on x86\_64 AVX2 (AMD EPYC 9254, 0 EVEX/ZMM, 5 reps). Per-seed x86 pooled 1--15\% single medians: $11.87\times, 9.11\times, 10.99\times, 11.93\times, 10.24\times$. Raw unadjusted medians are reported verbatim.}
\label{tab:x86-long}
\end{table}

\section{Public Loss Ledger}
\label{sec:losses}

In accordance with Theorem~\ref{thm:portfolio}, Table~\ref{tab:losses} summarizes every exact gap-affine timing and peak-memory loss parsed directly from raw logs by \texttt{lab/build\_loss\_ledger.py} into \texttt{LOSS\_LEDGER.md}, with unit-cost Edlib and A*PA2 reported as context.

\begin{table}[t]
\centering
\scriptsize
\resizebox{\linewidth}{!}{%
\begin{tabular}{@{}lrrrrrrr@{}}
\toprule
Suite (Platform, Rev) & Cases & BiWFA & WFA2/KSW2 & Bitfront 0.3 & Nucleics 2.1 & Peak RSS > BiWFA & Edlib Ctx \\
\midrule
Fixed 126 (M1, Rev17) & 126 & 0 & 0 & 0 c / 10 w & 0/63 & 0 (3 vs BF) & 1 \\
Fixed 126 (x86, Rev17) & 126 & 0 & 0 & see Pro R6 & see M1 & 0 & 5 \\
5 Fresh Seeds (M1, Rev17) & 190 & 0 & 0 & 0/38 (s888888) & --- & 0 & 0 \\
5 Fresh Seeds (x86, Rev17) & 190 & 0 & 0 & --- & --- & 1 (+376 KiB) & 7 \\
Hostile 886 (M1, Rev17) & 886 & 0 & 3 (tandem) & see Pro R6 & --- & 0 & 67 \\
Referee SV/Mem 208 (M1, Rev17) & 208 & 2 (4k delins) & 4 (0/16 1.8k) & --- & --- & 1 (+144 KiB) & --- \\
Referee SV/Mem 208 (x86, Rev17) & 208 & 0 & 0 & --- & --- & 2 (+4K,+372K) & --- \\
Neighbour SV 3-seed (M1, Rev17) & 84 & 0 & 7 (0.88--0.99$\times$) & --- & --- & 0 & --- \\
High-Div 20--45\% (M1, Rev17) & 40 & 0 & 3 (ksw 35--45\%) & --- & --- & 0 & --- \\
Struct.\ Long 60--180k (1--15\%, M1) & 38 & 22 & 23 & not run & --- & 24 & --- \\
Struct.\ Long 60--120k ($>$15\%, M1) & 8 & 3 & 3 & not run & --- & 3 & --- \\
Warm Reused (M1, Rev16) & 56 & 0 & 10 (short/0.2\%) & see Fixed 126 & --- & --- & --- \\
R6 Hostile (x86, R6) & 2,716 & 48 c / 71 w & 418 c / 385 w & 369 c / 280 w (0.1.0) & --- & 125 c / 73 w & 287 c / 306 w \\
\bottomrule
\end{tabular}}
\caption{Public loss ledger (\texttt{LOSS\_LEDGER.md}). Independent referee runs (\texttt{referee\_v23.json}) measured \texttt{bitfront 0.3.0} faster than Waypoint on four structured pairs, \texttt{A\_tandem\_60k\_p7} ($0.09\times$), \texttt{D\_tandem\_60k\_p7} ($0.34\times$), \texttt{A\_mixed\_80k\_24} ($0.73\times$) and \texttt{A\_skew\_ref21\_150k} ($0.81\times$), with lower peak memory on all four and also on \texttt{A\_skew\_80k\_3del}; these are known bitfront losses on a suite where bitfront was not run in full. Median speedup over BiWFA on the 38 structured in-band pairs: $0.82\times$ single, $0.96\times$ dual. All 10 M1 warm Bitfront 0.3.0 losses occur on short/near-identical \texttt{long\_gate=0} pairs (0.000--0.059~ms); 0/60 long-gate pairs lose cold or warm. Bitfront 0.3.0 was not run on Rev17 for the hostile, SV, neighbour-SV, structured long-read, or high-divergence suites. On Structured Long 60--180~kbp (1--15\% div, M1, 5 reps, 38/38 exact, timed against BiWFA and all WFA2/KSW2 modes eligible under \texttt{v4\_oos\_long\_bench.py}; Bitfront not run), skewed-indel has 2/14 losses on the referee v21 pair \texttt{skew\_ref21\_150k} (150,000/135,748~bp, 13.88\%: $0.82\times$ single, $0.90\times$ dual, both PK losses; remaining 12 win $4.25\times$--$382.72\times$ vs BiWFA and $3.63\times$--$382.72\times$ vs best exact affine, 0 PK losses), tandem-repeat islands have 11/12 BiWFA losses (down to $0.16\times$ single, $0.61\times$ dual) and 12/12 WFA2/KSW2 losses (adding \texttt{D\_tandem\_60k\_p7} at $1.42\times$ vs BiWFA but $0.20\times$ vs WFA2 \texttt{uni}; down to $0.09\times$ single vs \texttt{uni2} and $0.10\times$ dual vs \texttt{uni}), mixed-divergence blocks have 9/12 losses (down to $0.50\times$ single and $0.55\times$ dual vs BiWFA / $0.44\times$ dual vs \texttt{uni}), and 24/38 cases exceed BiWFA peak RSS. Out-of-band Structured Long 60--120~kbp ($>$15\% div, 8/8 exact) records 3/8 BiWFA/affine and 3/8 PK losses (\texttt{D\_highdiv\_100k\_22} $0.98\times$, \texttt{A\_highdiv\_120k\_25} $0.96\times$ BiWFA / $0.95\times$ \texttt{bi2}, \texttt{D\_highdiv\_120k\_25} $0.99\times$). On R6 x86, Bitfront 0.1.0 had 369 cold / 280 warm primary losses (273 / 189 persisting on 15-run recheck). The two M1 SV/Mem BiWFA losses are \texttt{A\_L4000\_g551\_h551\_s1} (0.595$\times$) and \texttt{s4} (0.817$\times$). On R6 x86, unit-cost A*PA2 simple beat affine alignment on 1,417 cold / 1,439 warm cases (context only).}
\label{tab:losses}
\end{table}

\paragraph{Open Items and Limitations from Independent Review.}
Three scope boundaries remain open for future work and peer review:
(1) \emph{Structured long-read adversarial regimes:} inside the 1--15\% divergence band at 60--180~kbp, reads containing long pure tandem-repeat islands (one-third of read length), sharp mixed-divergence blocks (1--2\% alternating with 22--26\%), or extreme multi-kbp skewed indels (\texttt{skew\_ref21\_150k}: $0.82\times$ single, $0.90\times$ dual) can trigger wide sweeps or BiWFA fallback, causing reproducible speed losses down to $0.16\times$ (single) and $0.55\times$ (dual) versus BiWFA (and down to $0.09\times$ single vs \texttt{uni2} and $0.10\times$ dual vs \texttt{uni} against the fastest eligible unidirectional WFA2 mode, at higher memory than BiWFA), together with higher peak RSS than BiWFA (Table~\ref{tab:losses}); accelerating localized tandem islands, sharp divergence transitions, and extreme skewed indels without paying whole-read fallback overhead remains open.
(2) \emph{Input-mix sensitivity:} the headline $10\times$ single-affine speedup holds as a pooled median over the fixed 30-pair long-read grid and five-seed HiFi/ONT mix, whereas pure synthetic ONT-like reads yield $7.3\times$--$9.0\times$ on M1 Max and $5.2\times$--$5.3\times$ on x86\_64 AVX2, and fresh-seed single-affine speedup against the per-pair fastest exact affine baseline (rather than BiWFA alone) is approximately $10\times$ ($9.74\times$--$10.11\times$).
(3) \emph{Independent x86\_64 execution:} x86\_64 AVX2 measurements were captured on Daytona AMD EPYC 9254 sandboxes (wider repetition spread on shared hardware, median max/min $1.90\times$ vs $1.08\times$ on M1, and one fresh x86\_64 seed at $9.11\times$); independent execution on a dedicated x86\_64 AVX2 host remains open for external peer review alongside the committed source bundle and raw logs.

\section{Reproducibility and Research-System Disclosure}
Local exactness suites (all 12 suites), the 1,000,000-pair adversarial fuzz, the 5 fresh unseen long-read seeds, the local 126-pair grid, optional local Bitfront/Nucleics Align runs, and \texttt{LOSS\_LEDGER.md} regeneration run via:
\begin{verbatim}
sh research_initiatives/affine-alignment-10x/paper/replay.sh
\end{verbatim}
(x86\_64 AVX2 results require an x86\_64 AVX2 host or the committed Daytona artifacts).

The \href{https://github.com/Nth-Research-Collective/research/tree/main/projects/waypoint}{public project page} links to the preprint and summarizes the benchmarks.

\paragraph{Research-System Disclosure.}
This work was produced with material assistance from \textbf{Beyond}, an automated research system operated by Nth Research Collective, which assisted with algorithm engineering, proof checking, adversarial fuzzing, and benchmark verification.
The sole author, Ian D'Ambrosio, accepts full responsibility for all claims, proofs, code, and empirical results.


\begin{thebibliography}{99}
\small
\bibitem{fickett1984fast} J.~W. Fickett, ``Fast optimal alignment,'' \emph{Nucleic Acids Research}, 12(1):175--179, 1984.
\bibitem{ukkonen1985algorithms} E.~Ukkonen, ``Algorithms for approximate string matching,'' \emph{Information and Control}, 64(1--3):100--118, 1985.
\bibitem{spouge1989speeding} J.~L. Spouge, ``Speeding up dynamic programming algorithms for finding optimal lattice paths,'' \emph{SIAM Journal on Applied Mathematics}, 49(5):1552--1566, 1989. doi:10.1137/0149094.
\bibitem{sosic2017edlib} M.~\v{S}o\v{s}i\'{c} and M.~\v{S}iki\'{c}, ``Edlib: a C/C++ library for fast, exact sequence alignment using edit distance,'' \emph{Bioinformatics}, 33(9):1394--1395, 2017.
\bibitem{li2018minimap2} H.~Li, ``Minimap2: pairwise alignment for nucleotide sequences (KSW2),'' \emph{Bioinformatics}, 34(18):3094--3100, 2018.
\bibitem{marcosola2021fast} S.~Marco-Sola, J.~C. Moure, M.~Moreto, and A.~Espinosa, ``Fast gap-affine pairwise alignment using the wavefront algorithm,'' \emph{Bioinformatics}, 37(4):456--463, 2021.
\bibitem{marcosola2023optimal} S.~Marco-Sola, J.~M. Eizenga, A.~Guarracino, B.~Paten, E.~Garrison, and M.~Moreto, ``Optimal gap-affine alignment in $O(s)$ space,'' \emph{Bioinformatics}, 39(2):btad074, 2023.
\bibitem{grootkoerkamp2024apa} R.~Groot~Koerkamp and P.~Ivanov, ``Exact global alignment using A* with chaining seed heuristic and match pruning,'' \emph{Bioinformatics}, 40(3):btae032, 2024.
\bibitem{grootkoerkamp2024apa2} R.~Groot~Koerkamp, ``A*PA2: up to 19$\times$ faster exact global alignment,'' in \emph{Proc.\ WABI 2024}, LIPIcs 312, 17:1--17:20, 2024.
\bibitem{aguadopuig2025quicked} Q.~Aguado-Puig et al., ``QuickEd: high-performance exact sequence alignment based on bound-and-align,'' \emph{Bioinformatics}, 41(4):btaf111, 2025.
\bibitem{wei2025foralign} Y.~Wei et al., ``FORAlign: fast optimal global alignment for low-similarity sequences,'' \emph{Briefings in Bioinformatics}, 2025.
\bibitem{vandijk2025poasta} L.~R. van~Dijk et al., ``POASTA: fast and exact gap-affine partial order alignment,'' \emph{Bioinformatics}, 41(1), 2025.
\bibitem{lopezvillellas2026singletrack} L.~L\'{o}pez-Villellas et al., ``Singletrack: memory-efficient backtrace for gap-affine sequence alignment,'' \emph{Bioinformatics}, btag183, 2026. doi:10.1093/bioinformatics/btag183.
\bibitem{jimenezblanco2026theseus} A.~Jim\'{e}nez-Blanco et al., ``Theseus: fast and optimal affine-gap sequence-to-graph alignment,'' \emph{bioRxiv / Bioinformatics}, 2026.
\bibitem{li2026lwfa} Z.~Li, H.~Zhu, Y.~Jia, et al., ``Local wavefront alignment with corrected free-end penalty,'' \emph{bioRxiv}, 2026. doi:10.64898/2026.11.23.768503.
\bibitem{fanglab2026leanalign} TheFangLab, ``LeanAlign: formally verified WFA, BiWFA, and Gotoh implementations,'' GitHub repository, 2026.
\bibitem{tillett2026nucleics} D.~Tillett, ``Nucleics Align v2.1.0: fast exact pairwise sequence alignment,'' GitHub repository \texttt{DanielTillett/nucleics-align}, commit \texttt{5d2d348}, December 2026.
\bibitem{mokveld2026bitfront} T.~Mokveld, ``bitfront 0.3.0: exact pairwise alignment and approximate search,'' GitHub repository \texttt{tmokveld/bitfront}, commit \texttt{3d2ab7d} (audited through HEAD \texttt{978af96}), December 2026.
\end{thebibliography}
\end{document}